\documentclass[aps,prb,reprint,superscriptaddress,amsmath,amssymb,floatfix,longbibliography,nobibnotes,showkeys]{revtex4-2}

\usepackage{graphicx}
\usepackage{bm}
\usepackage[colorlinks=true,citecolor=blue,linkcolor=blue,urlcolor=blue]{hyperref}

\graphicspath{{./}{./Figures/}}

\newcommand{\hcite}[2]{\href{https://doi.org/#1}{#2}}

\begin{document}
\title{Magnon topology in dice-lattice Kitaev magnets:\\ Flat-band constraints and distinct transverse responses}

\author{Houlin Li}
\affiliation{College of Aerospace Engineering, College of Materials Science and Technology, and College of Physics, Nanjing University of Aeronautics and Astronautics, Nanjing 211106, China}

\author{Zhongfu Hou}
\affiliation{College of Aerospace Engineering, College of Materials Science and Technology, and College of Physics, Nanjing University of Aeronautics and Astronautics, Nanjing 211106, China}

\author{Qiang Luo}
\email[Corresponding author. E-mail: ]{qiangluo@nuaa.edu.cn}
\affiliation{College of Aerospace Engineering, College of Materials Science and Technology, and College of Physics, Nanjing University of Aeronautics and Astronautics, Nanjing 211106, China}
\affiliation{Key Laboratory of Aerospace Information Perception and Physics (NUAA), MIIT, Nanjing 211106, China}

\date{\today}

\begin{abstract}
Flat bands in topological magnon systems have attracted interest, yet their exchange conditions and transport signatures remain less understood. The dice lattice, with inequivalent hub and rim sites, provides a natural setting to investigate both. Using linear spin-wave theory, we study the [111]-polarized dice-lattice $J$--$K$--$\Gamma$--$\Gamma'$ model and identify five Chern sectors, one hosting a dispersive middle band with Chern number $-3$. A determinant analysis shows that an exactly flat middle band requires normal-hopping or anomalous-pairing cancellation, both enforcing band contacts and precluding spectral isolation. Despite these contacts, hopping cancellation yields a flat band with a well-defined Chern number of $+1$. These two cancellation mechanisms also have distinct transport consequences: pairing cancellation eliminates both thermal Hall and conventional spin Nernst responses, whereas only the latter must vanish upon hopping cancellation. The spin Nernst coefficient touches or crosses zero depending on the exchange path. Our results reveal how lattice interference governs magnon topology, flat-band formation, and transverse heat and spin transport.
\end{abstract}


\maketitle

\section{Introduction}
Topological spin excitations, evidenced by magnon band spectroscopy, chiral edge propagation, and transverse heat transport, have brought the geometric properties of magnetic insulators into focus~\cite{Chisnell2015,McClartyReview2022,Czajka2023,ZhangNatMater2025,BaiPRL2026}. Bond-directional exchanges offer an alternative route to topological magnons through anomalous pairing, without invoking Dzyaloshinskii--Moriya interactions~\cite{McClarty2018,Joshi2018}. More generally, generalized Onsager relations establish that symmetric anisotropic exchange can generate magnon thermal Hall transport~\cite{ZhouNiuGao2026}. Honeycomb Kitaev models exhibit field- and exchange-controlled Chern transitions and thermal Hall responses in polarized and spin-flop regimes~\cite{Chern2021,ZhangChern2021,Zhang2021,Chern2024,LiZhao2025,Mosadeq2025}, while noncollinear Kitaev--$\Gamma$ textures show related signatures~\cite{KenChen2024}. On kagome, Lieb, and star lattices, connectivity enriches magnon topology~\cite{Zhuo2021,LiKagome2023,Zhuo2024,Zou2025}. In particular, the star lattice supports topological flat bands and dominant Chern sectors with $|C|=2$~\cite{Zou2025}. These results motivate examining how connectivity and anomalous pairing constrain multiband magnon topology.

The $\alpha$-$T_3$ family interpolates between the honeycomb ($\alpha=0$) and dice ($\alpha=1$) lattices, providing a natural setting for interference-induced flat bands~\cite{Dora2011,Raoux2014}. Ferromagnetic $\alpha$-$T_3$ models with Dzyaloshinskii--Moriya interactions support $|C|=2$ bands and thermal Hall transport~\cite{Saleem2025}, while an antiferromagnetic study found the sector $(-2,2,0)$ and enhanced thermal Hall and spin Nernst responses~\cite{Luo2026}. On the dice lattice, pseudodipolar exchange and magnetic anisotropy provide further means of tuning magnon topology and thermal Hall transport~\cite{Debnath2025}. An open question is how nearest-neighbor bond-directional exchanges and hub--rim interference jointly give rise to high-Chern bands and shape transverse heat and spin transport.

Flat bands occur in a wide range of lattice models, but their realization is subject to certain constraints~\cite{Leykam2018,ZhouFOP2025}. In particular, an isolated, exactly flat band cannot carry a nonzero Chern number in periodic tight-binding models with finite-range hopping~\cite{ChenNoGo2014}. At band contacts, however, the singularity of Bloch wave functions becomes an important consideration~\cite{Rhim2019,Rhim2021}. Anomalous pairing adds further complexity, as the spectrum and band geometry follow from the bosonic Bogoliubov dynamical matrix~\cite{KondoReview2020,Chaudhary2021}. For dice-lattice magnons, it is thus natural to ask under what exchange conditions the middle band becomes exactly flat, whether it must touch neighboring bands, and how such contacts affect its Chern topology.

Transverse transport presents a related but different question. The thermal Hall coefficient depends on the Bose-weighted Berry curvature rather than on Chern numbers alone, reflecting its sensitivity to magnetic excitations, topology, and temperature~\cite{Neumann2022,ZhangReview2024}. The conventional spin Nernst response further depends on spin-current matrix elements, which cannot generally be reduced to a band spin expectation value times the ordinary Berry curvature when anomalous pairing breaks spin conservation~\cite{Hopfner2025,KoyamaNasu2025}. Related transverse responses have also been explored for crystal-field excitations in quantum paramagnets and topological triplons in dimer magnets~\cite{Lu2024,Esaki2025}. It remains unclear whether normal-hopping and anomalous-pairing cancellation impose identical transport constraints and how complex pairing phases contribute.

Here we investigate the $[111]$-polarized dice-lattice $J$--$K$--$\Gamma$--$\Gamma'$ model using linear spin-wave theory. Along two representative exchange cuts, we identify five Chern sectors, including one hosting a dispersive middle band with $C_2=-3$. We analytically show that exact middle-band flatness requires either normal-hopping or anomalous-pairing cancellation, both enforcing band contacts and precluding spectral isolation in the nearest-neighbor model. Despite these contacts, hopping cancellation yields a flat band with a well-defined Chern number $C_{\mathrm{fb}}=+1$, in contrast to the singular flat band arising from pairing cancellation. Pairing cancellation eliminates both thermal Hall and conventional spin Nernst responses, whereas hopping cancellation eliminates only the latter, allowing finite thermal Hall transport mediated by complex pairing phases. Our results connect lattice interference and exchange-induced flatness to the distinct geometric and operator origins of transverse magnon transport.

\section{Model and theory}\label{sec:theory}
\subsection{Dice geometry and exchange interactions}
\begin{figure}[t]
\centering
\includegraphics[width=0.95\columnwidth]{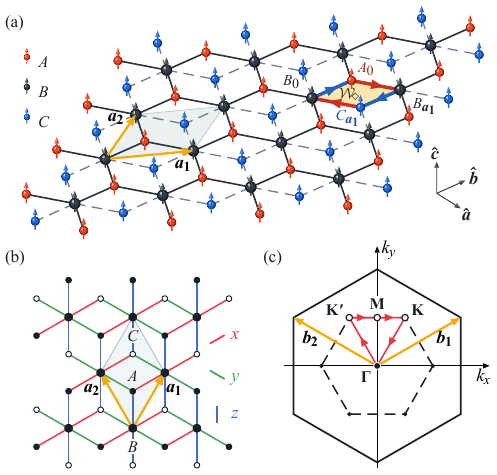}
\caption{Dice-lattice conventions. (a) Local dice geometry with an oriented $x$--$z$ rhombus used to construct the gauge-invariant pairing loop $\mathcal W_\diamond$ in Eq.~\eqref{eq:loopphase}. (b) Bond colors specify the $x,y,z$ exchange tensors on the equal-link dice lattice, whose three-site unit cell contains two rim sites ($A,C$) and one hub site ($B$). (c) Reciprocal vectors and high-symmetry path. The dashed inner hexagon is the first Brillouin zone; the outer hexagon includes repeated zones.}
\label{fig:model}
\end{figure}

We consider the dice lattice shown in Fig.~\ref{fig:model}, with two coordination-three rim sites ($A$ and $C$) and one coordination-six hub ($B$) per unit cell. Its hub--rim connectivity permits destructive interference of rim amplitudes at the hub. Equal $AB$ and $BC$ exchanges correspond to the $\alpha=1$ limit of the $\alpha$-$T_3$ lattice. With nearest-neighbor distance $a$, we use $\bm a_{1,2}=a(\pm\sqrt3/2,3/2)$ and basis positions $\bm r_A=(0,0)$, $\bm r_B=(0,-a)$, and $\bm r_C=(0,-2a)$.

In a magnetic field along $[111]$, the nearest-neighbor spin Hamiltonian reads
\begin{align}
H={}&\sum_{\langle ij\rangle_\gamma}\bigl[J\bm S_i\!\cdot\!\bm S_j
 +K S_i^\gamma S_j^\gamma
 +\Gamma(S_i^\alpha S_j^\beta+S_i^\beta S_j^\alpha)\nonumber\\
&\hphantom{\sum_{\langle ij\rangle_\gamma}\bigl[}
 +\Gamma'\{S_i^\gamma(S_j^\alpha+S_j^\beta)
 +(S_i^\alpha+S_i^\beta)S_j^\gamma\}\bigr]\nonumber\\
&-h\sum_i\bm{n}\!\cdot\!\bm S_i,
\label{eq:Hspin}
\end{align}
where $(\alpha,\beta,\gamma)$ cyclically permutes $(x,y,z)$, $\bm{n}=(1,1,1)/\sqrt3$, and $J$, $K$, $\Gamma$, and $\Gamma'$ are the Heisenberg, Kitaev, and two symmetric off-diagonal exchanges~\cite{CuiFOP2023}. For dimensionless spins of length $S$, $h=g_\parallel\mu_B B_{\mathrm{ext}}$ is the Zeeman energy. The exchange tensor on a $z$ bond is
\begin{equation}
\mathsf J_z=\begin{pmatrix}J&\Gamma&\Gamma'\\\Gamma&J&\Gamma'\\\Gamma'&\Gamma'&J+K\end{pmatrix}\!;
\label{eq:tensor}
\end{equation}
The tensors $\mathsf J_x$ and $\mathsf J_y$ follow by cyclic permutation. For convenience, we fix the exchange energy scale $E_0=\sqrt{J^2+K^2+\Gamma^2+\Gamma'^2}$ and adopt the hyperspherical parametrization of Ref.~\cite{Zou2025},
\begin{equation}
\left\{
\begin{aligned}
J      &= E_0\cos\theta,\\
K      &= E_0\sin\theta\cos\phi,\\
\Gamma &= E_0\sin\theta\sin\phi\cos\psi,\\
\Gamma'    &= E_0\sin\theta\sin\phi\sin\psi.
\end{aligned}
\right.
\label{eq:parameterization}
\end{equation}
Here $0\le\theta,\phi,\psi<2\pi$. We also introduce the dimensionless field $\bar{h}=h/(E_0S)$.

\subsection{Spin-wave and Bogoliubov Hamiltonian}
To describe magnon excitations in the $[111]$-polarized state, we introduce a local spin frame with $\bm e_1=(1,1,-2)/\sqrt6$, $\bm e_2=(-1,1,0)/\sqrt2$, and $\bm e_3=\bm{n}$. To leading Holstein--Primakoff order~\cite{Toth2015}, $\bm S_i=\bm{n}(S-n_i)+\sqrt{S/2}\,[\bm e_-d_i+\bm e_+d_i^\dagger]$, where $n_i=d_i^\dagger d_i$ and $\bm e_\pm=\bm e_1\pm i\bm e_2$. The quadratic theory is specified by three real dimensionless coefficients, namely the longitudinal shift $Q$, normal hopping $\tau$, and anomalous pairing $p$, given by
\begin{align}
 Q&=(3J+K+2\Gamma+4\Gamma')/E_0,\nonumber\\
 \tau&=(3J+K-\Gamma-2\Gamma')/(3E_0),\nonumber\\
 p&=(K+2\Gamma-2\Gamma')/(3E_0).
\label{eq:Qtp}
\end{align}
The pairing projection $\bm e_+^T\mathsf J_\gamma\bm e_+/(2E_0)=p\zeta_\gamma$ gives $(\zeta_x,\zeta_y,\zeta_z)=(\zeta^*,\zeta,1)$, where $\zeta=e^{2\pi i/3}$. The quadratic contribution of a $\gamma$ bond is
\begin{align}
\frac{H^{(2)}_{ij,\gamma}}{E_0S}={}&-\frac Q3(n_i+n_j)+\tau(d_i^\dagger d_j+d_j^\dagger d_i)\nonumber\\
& + p(\zeta_\gamma d_i^\dagger d_j^\dagger + \zeta_\gamma^*d_i d_j).
\label{eq:bond}
\end{align}
The $\tau$ and $p$ terms describe number-conserving hopping and bond-dependent pair creation or annihilation, respectively; Heisenberg exchange contributes only to the former. The $x$--$z$ rhombus in Fig.~\ref{fig:model}(a) illustrates the pairing-phase loop analyzed in Sec.~\ref{sec:transport}.

Since $\sum_\gamma\mathsf J_\gamma\bm{n}=E_0Q\bm{n}$, the bulk polarized state is stationary; local stability is examined separately in Sec.~\ref{sec:stability}. The different hub and rim coordinations give diagonal energies $e=\bar{h}-2Q$ and $d=\bar{h}-Q$, respectively. Their offset $d-e=Q$ cannot be absorbed into a uniform field shift.

We use $d_{\mu,\bm R}=N_c^{-1/2}\sum_{\bm{k}}e^{i\bm{k}\cdot\bm R}d_{\mu,\bm{k}}$ ($\mu=A,B,C$), with $N_c$ unit cells and $d_{A,\bm{k}}=a_{\bm{k}}$, $d_{B,\bm{k}}=b_{\bm{k}}$, $d_{C,\bm{k}}=c_{\bm{k}}$. For $q_i=\bm{k}\cdot\bm a_i$, the structure factors are $f_{\bm{k}}=1+e^{iq_1}+e^{iq_2}$ and $g_{\bm{k}}=1+\zeta^*e^{iq_1}+\zeta e^{iq_2}$. In the Nambu basis $\Psi_{\bm{k}}=(a_{\bm{k}},b_{\bm{k}},c_{\bm{k}},a_{-\bm{k}}^\dagger,b_{-\bm{k}}^\dagger,c_{-\bm{k}}^\dagger)^T$, the quadratic Hamiltonian reads
\begin{equation}
H_2=E_{\mathrm c}+\frac{E_0S}{2}\sum_{\bm{k}}\Psi_{\bm{k}}^\dagger\mathcal H_{\bm{k}}\Psi_{\bm{k}},\quad
\mathcal H_{\bm{k}}=\begin{pmatrix}A_{\bm{k}}&B_{\bm{k}}\\B_{\bm{k}}^\dagger&A_{-\bm{k}}^T\end{pmatrix},
\label{eq:BdG}
\end{equation}
where $E_{\mathrm c}$ is independent of the magnon operators and
\begin{align}
A_{\bm{k}}&=\begin{pmatrix}d&\tau f_{\bm{k}}&0\\\tau f_{\bm{k}}^*&e&\tau f_{\bm{k}}\\0&\tau f_{\bm{k}}^*&d\end{pmatrix},\nonumber\\
B_{\bm{k}}&=\begin{pmatrix}0&pg_{\bm{k}}&0\\pg_{-\bm{k}}&0&pg_{\bm{k}}\\0&pg_{-\bm{k}}&0\end{pmatrix}.
\label{eq:AB}
\end{align}
The normal and anomalous blocks depend on $f_{\bm{k}}$ and $g_{\bm{k}}$, respectively. In this gauge $A_{-\bm{k}}^T=A_{\bm{k}}$ and $B_{-\bm{k}}^T=B_{\bm{k}}$, but $g_{-\bm{k}}\ne g_{\bm{k}}^*$ in general; this distinction is essential to the pairing-phase structure explored below.

The bosonic spectrum follows from $\mathcal D_{\bm{k}}=\eta\mathcal H_{\bm{k}}$, with $\eta=\operatorname{diag}(I_3,-I_3)$, by solving $\mathcal D_{\bm{k}}\bm v_{n\bm{k}}=\epsilon_{n\bm{k}}\bm v_{n\bm{k}}$ with metric normalization $\bm v_{n\bm{k}}^\dagger\eta\bm v_{m\bm{k}}=\sigma_n\delta_{nm}$ ($\sigma_n=\pm1$)~\cite{Colpa1978,Shindou2013,KondoReview2020}. We order the three positive-norm energies as $E_{n\bm{k}}=E_0S\epsilon_{n\bm{k}}$ ($n=1,2,3$), with particle and hole components $u_{\mu n}(\bm{k})$ and $v_{\mu n}(\bm{k})$. The paraunitary eigenvector matrix $\mathsf T$ obeys $\mathsf T^\dagger\eta\mathsf T=\eta$~\cite{Lein2019,Chaudhary2021}.

Eliminating the hole amplitudes yields an effective equation for the particle vector $\bm u$,
\begin{equation}
\bigl[A_{\bm{k}}-B_{\bm{k}}(A_{-\bm{k}}^{T}+\epsilon I_3)^{-1}B_{\bm{k}}^{\dagger}\bigr]\bm u=\epsilon\bm u.
\label{eq:eliminate}
\end{equation}
For $\bar{h}$ large compared with the exchanges, the leading correction $-B_{\bm{k}}B_{\bm{k}}^\dagger/(2\bar{h})$ induces a rim--rim coupling $-p^2g_{\bm{k}}g_{-\bm{k}}^*/(2\bar{h})$ without a direct $AC$ bond. Its complex momentum dependence survives at $\tau=0$, providing a pairing-mediated route to Berry curvature and thermal Hall transport (Sec.~\ref{sec:transport})~\cite{McClarty2018,Peano2016}. All finite-field results use the full dynamical matrix.

\begin{table*}[t]
\caption{Analytic local-stability thresholds $\bar{h}_{\mathrm{loc}}=h_{\mathrm{loc}}/(E_0S)$ on the $K$--$\Gamma$ and $\Gamma$--$\Gamma'$ cuts. The variables $U,W$ are given in Eq.~\eqref{eq:envelopeangles}, with $u_0=|U|$, $w_0=|W|$, and $\mathcal F$ defined in Eq.~\eqref{eq:envelopefunction}. Branches i, ii, and iii correspond to soft modes at $\bm{\mathrm{\Gamma}}$, $\mathbf{M}$, and along $\mathbf{K}$--$\mathbf{M}$, respectively, when $\bar{h}_{\mathrm{loc}}>0$. At $u_0=w_0>0$, the soft mode extends along $\bm{\mathrm{\Gamma}}$--$\mathbf{M}$; at $u_0=0<w_0$, branch iii reaches $\mathbf{K},\mathbf{K}'$.}
\label{tab:envelope}
\centering
\small
\renewcommand{\arraystretch}{2.2}
\begin{tabular*}{\textwidth}{@{\extracolsep{\fill}}lccc@{}}
\noalign{\hrule height 0.8pt}
Branch / soft mode & Domain & $\bar{h}_{\mathrm{loc}}$ ($K$--$\Gamma$) & $\bar{h}_{\mathrm{loc}}$ ($\Gamma$--$\Gamma'$)\\
\hline
i / $\bm{\mathrm{\Gamma}}$ & $u_0\ge w_0$ & $\displaystyle\left[\frac{3W+\sqrt{W^2+8U^2}}{2}\right]_+$ & $\displaystyle[3U+\sqrt3 u_0]_+$\\
ii / $\mathbf{M}$ & $r_c w_0\le u_0<w_0$ & $\displaystyle\left[\frac{3W+\sqrt{W^2+\tfrac89(u_0+2w_0)^2}}{2}\right]_+$ & $\displaystyle\left[3U+\sqrt{U^2+\tfrac29(u_0+2w_0)^2}\right]_+$\\
iii / $\mathbf{K}$--$\mathbf{M}$ & $0\le u_0<r_c w_0$ & $\displaystyle\left[\frac{3W+w_0\sqrt{1+4\mathcal F(u_0,w_0)}}{2}\right]_+$ & $\displaystyle\left[3U+\sqrt{U^2+w_0^2\mathcal F(u_0,w_0)}\right]_+$\\
\noalign{\hrule height 0.8pt}
\end{tabular*}
\end{table*}

\subsection{Band topology and transverse transport}\label{sec:bandtransport}
The magnon eigenstates obtained above provide the basis for calculating band topology and transverse transport in the full six-mode Bogoliubov formalism~\cite{Matsumoto2014,KondoReview2020}. In the cell-periodic Fourier gauge, the physical-position velocity vertex is
\begin{align}
\mathcal V_\mu&=\partial_{k_\mu}\mathcal H-i[\mathcal R_\mu,\mathcal H],\nonumber\\
\mathcal R_\mu&=I_2\otimes\operatorname{diag}(r_{A\mu},r_{B\mu},r_{C\mu}).
\label{eq:velocity}
\end{align}
Here $\mu=x,y$ denotes a Cartesian direction, and lengths are measured in units of $a$. The commutator accounts for intracell positions omitted from the Fourier phase. With $X_{nm}=\bm v_n^\dagger\mathcal V_x\bm v_m$ and $Y_{nm}=\bm v_n^\dagger\mathcal V_y\bm v_m$, the bosonic Berry curvature of each positive-energy band ($n=1,2,3$) can be evaluated as~\cite{Xiao2010,Shindou2013}
\begin{equation}
 \Omega_n=-2\operatorname{Im}\sum_{m\ne n}
 \frac{\sigma_m X_{nm}Y_{mn}}{(\epsilon_n-\epsilon_m)^2}.
\label{eq:kubo}
\end{equation}
The sum runs over all six modes, with bosonic norms $\sigma_m=\pm1$ and signed eigenvalues $\epsilon_m$.

For each isolated positive-energy magnon band, the Chern number is
\begin{equation}
C_n=\frac{1}{2\pi}\int_{\mathrm{BZ}}\Omega_n(\bm{k})\,\mathrm{d}^2k.
\label{eq:chern}
\end{equation}
We adopt the sign convention $(\bm a_1\times\bm a_2)_z>0$ with the magnetic field along $+[111]$. The Chern numbers are evaluated using the gauge-invariant link-variable method with metric-normalized overlaps~\cite{Fukui2005}, refining the momentum mesh near small band gaps. We use the physical-position convention for transport, while the integrated Chern numbers are gauge independent.

Beyond characterizing band topology, the Berry curvature also governs transverse heat transport. For one two-dimensional layer, the intrinsic thermal Hall conductivity is~\cite{Matsumoto2011,Matsumoto2011B,Matsumoto2014}
\begin{equation}
 \kappa_{xy}=-\frac{k_B^2T}{\hbar}\sum_{n=1}^3\int_\mathrm{BZ}\frac{\mathrm{d}^2k}{(2\pi)^2}
 c_2(\rho_{n\bm{k}})\Omega_n(\bm{k}),
\label{eq:hall}
\end{equation}
The occupation is $\rho_{n\bm{k}}=[\exp(E_{n\bm{k}}/k_BT)-1]^{-1}$. We use $c_j(\rho)=\int_0^\rho\mathrm{d} x\,\ln^j[(1+x)/x]$ ($j=1,2$), including the equilibrium circulating-current correction in $c_2$~\cite{Matsumoto2011B,Murakami2017}. We use $j_x^Q=-\kappa_{xy}\partial_yT$; a three-dimensional conductivity additionally requires the layer spacing.

Because anomalous pairing does not conserve spin along $+[111]$, the spin Nernst response requires an explicit spin-current vertex~\cite{Cheng2016,Zyuzin2016,Kondo2019,ZhangSNE2022,Hopfner2025}. The spin operator in the original Nambu basis is $O=-\hbar I_6$. For the full paraunitary matrix $\mathsf T$, we define $\widetilde O=-\hbar\mathsf T^\dagger\mathsf T$ and the symmetrized spin current
\begin{equation}
 J_\mu^s=\tfrac12(\widetilde O\eta X_\mu+X_\mu\eta\widetilde O),
 \qquad X_\mu=\mathsf T^\dagger\mathcal V_\mu\mathsf T.
\label{eq:spin_current}
\end{equation}
Here $\mu=x,y$. The dimensionless spin expectation of a positive-energy mode is $\mathcal S_n=(\widetilde O)_{nn}/\hbar$. The corresponding spin Berry curvature and spin Nernst coefficient are
\begin{align}
 \Omega_n^s&=-\operatorname{Im}\sum_{m\ne n}\sigma_m
 \frac{(J_x^s)_{nm}Y_{mn}-(J_y^s)_{nm}X_{mn}}
 {(\epsilon_n-\epsilon_m)^2},\label{eq:spincurv}\\
 \Upsilon_{xy}&=\frac{k_B}{\hbar}\sum_{n=1}^3\int_\mathrm{BZ}\frac{\mathrm{d}^2k}{(2\pi)^2}
 c_1(\rho_{n\bm{k}})\Omega_n^s(\bm{k}).
\label{eq:nernst}
\end{align}
We adopt $j_x^s=-\Upsilon_{xy}\partial_yT$. In general $\Omega_n^s\ne\hbar\mathcal S_n\Omega_n$, because particle--hole mixing changes the current matrix elements~\cite{Hopfner2025}. We use the symmetrized spin current in Eq.~\eqref{eq:spin_current}, without the torque-dipole contribution. In spin-nonconserving magnets, a conserved-current formulation can yield additional quantum-metric-related contributions and a different spin Nernst response~\cite{KoyamaNasu2025}. Such contributions and boundary spin accumulation are beyond the present scope.

\section{Results and discussion}

\subsection{Local stability and topological phase diagrams}\label{sec:stability}

We consider two representative cuts of the exchange-parameter
space defined by Eq.~\eqref{eq:parameterization}.
For the $K$--$\Gamma$ cut, we set $\theta=\pi/2$ and
$\psi=0$, giving $J=\Gamma'=0$, $K=E_0\cos\phi$, and
$\Gamma=E_0\sin\phi$.
For the $\Gamma$--$\Gamma'$ cut, we set
$\theta=\phi=\pi/2$, giving $J=K=0$,
$\Gamma=E_0\cos\psi$, and $\Gamma'=E_0\sin\psi$.
Both angles vary over $[0,2\pi)$.
These cuts obey $Q=3p$ and $Q=-6\tau$, respectively [Eq.~\eqref{eq:Qtp}], allowing us to compare how hopping and pairing affect stability and topology. Numerical results use $S=1$ unless stated otherwise.

\begin{figure}[t]
\centering
\includegraphics[width=0.95\columnwidth]{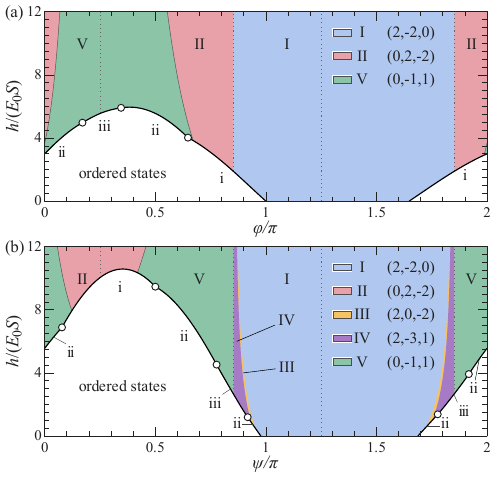}
\caption{Local stability and magnon Chern sectors on the (a) $K$--$\Gamma$ and (b) $\Gamma$--$\Gamma'$ cuts. Black curves show the analytic threshold $\bar{h}_{\mathrm{loc}}$ from Table~\ref{tab:envelope}; labels i--iii identify the soft-mode branches. In the locally stable region, colors denote the ordered Chern tuples $(C_1,C_2,C_3)$ listed in the legends. Thin internal lines indicate contacts between positive-energy bands; at the dotted contacts, individual Chern numbers require a continuous extension of the corresponding band projectors. White regions indicate local instability of the polarized state. Zero-clipped threshold segments need not correspond to soft-mode lines.}
\label{fig:phase}
\end{figure}

\begin{figure*}[t]
\centering
\includegraphics[width=0.95\textwidth]{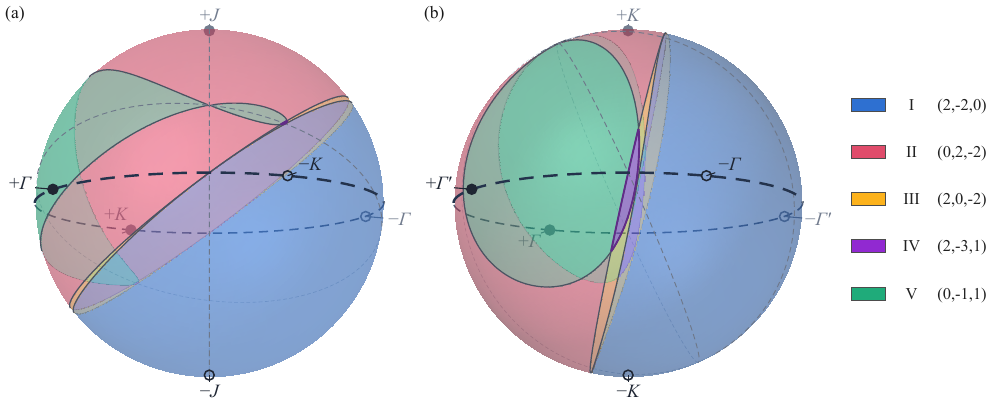}
\caption{Magnon Chern sectors on two unit spheres in exchange space at $\bar{h}=12$: (a) $(J,K,\Gamma)/E_0$ with $\Gamma'=0$ and (b) $(K,\Gamma,\Gamma')/E_0$ with $J=0$. Colors and ordered Chern tuples follow Fig.~\ref{fig:phase}. Sector IV occupies narrow regions on the first sphere but extends over more visible regions on the second.}
\label{fig:spheres}
\end{figure*}

We first determine the local stability of the polarized state. The quadratic Hamiltonian $\mathcal H_{\bm{k}}$ must be positive definite throughout the Brillouin zone. We denote by $\bar{h}_{\mathrm{loc}}$ the nonnegative threshold above which this condition holds. The resulting boundaries are shown in Fig.~\ref{fig:phase}, with analytic expressions in Table~\ref{tab:envelope}.

For positive $\bar{h}_{\mathrm{loc}}$, the soft modes occur at $\bm{\mathrm{\Gamma}}$, $\mathbf{M}$, or intermediate momenta along $\mathbf{K}$--$\mathbf{M}$. To express these branches, we introduce

\begin{equation}
 (U,W)=\begin{cases}
 (\cos\phi-\sin\phi,\;\cos\phi+2\sin\phi),&K\text{--}\Gamma,\\
 (\cos\psi+2\sin\psi,\;2\cos\psi-2\sin\psi),&\Gamma\text{--}\Gamma'.
 \end{cases}
 \label{eq:envelopeangles}
\end{equation}
Here $U$ and $W$ are signed, whereas $u_0=|U|$ and $w_0=|W|$ enter the domains in Table~\ref{tab:envelope}. We also define $[x]_+=\max(0,x)$ and $r_c=(\sqrt{33}-5)/4$. For $0\le u_0<r_cw_0$, let
\begin{equation}
 \mathcal F(u_0,w_0)=\frac{w_0^2-2u_0w_0-u_0^2}{w_0^2-2u_0w_0-2u_0^2}.
 \label{eq:envelopefunction}
\end{equation}
The denominator is positive in this domain.

Branch iii is noteworthy because its soft modes generally lie away from $\bm{\mathrm{\Gamma}}$, $\mathbf{K}$, and $\mathbf{M}$; a search restricted to these points would miss them. The positive-part operation clips negative thresholds to zero over $\pi\le\phi\le2\pi-\arctan(2)$ and $\pi-\arctan(1/14)\le\psi\le2\pi-\arctan(3/2)$, respectively. Such segments need not be soft-mode lines. The thresholds determine local stability, not the energetic competition with other magnetic states.

Within the locally stable polarized regime shown in Fig.~\ref{fig:phase}, the $K$--$\Gamma$ cut exhibits three distinct Chern sectors (I, II, and V), whereas the $\Gamma$--$\Gamma'$ cut supports all five. Their ordered Chern tuples $(C_1,C_2,C_3)$ are I: $(2,-2,0)$, II: $(0,2,-2)$, III: $(2,0,-2)$, IV: $(2,-3,1)$, and V: $(0,-1,1)$. The zero-Chern band occupies different positions in sectors I--III. Notably, sector IV reaches the largest absolute Chern number $|C|=3$ even at $J=K=0$, demonstrating that symmetric off-diagonal exchanges alone can support high-Chern magnon bands. The Chern numbers in each sector sum to zero, as expected for the complete positive-energy band structure~\cite{Shindou2013}. Along the $\Gamma$--$\Gamma'$ cut, the off-diagonal exchanges modify all three coefficients $Q$, $\tau$, and $p$ [Eq.~\eqref{eq:Qtp}], thereby affecting the hub--rim energy offset, normal hopping, and anomalous pairing.

The five Chern sectors are not restricted to the representative cuts. Figure~\ref{fig:spheres} maps the topology at fixed field $\bar{h}=12$ on two unit spheres in exchange space, $(J,K,\Gamma)/E_0$ with $\Gamma'=0$ and $(K,\Gamma,\Gamma')/E_0$ with $J=0$. Sector IV persists away from the cuts, occupying narrow regions of the first sphere and more prominent regions when $\Gamma'$ is allowed to vary. The sphere maps display how these sectors extend beyond the two representative cuts.

The stability boundaries and band contacts in Fig.~\ref{fig:phase} have different physical origins. For $\bar{h}_{\mathrm{loc}}>0$, the stability envelopes correspond to magnon modes softening to zero energy, whereas the internal lines mark contacts between positive-energy bands within the locally stable polarized regime. At these contacts, individual Chern numbers are generally ill-defined unless the corresponding band projectors admit continuous extensions through the degeneracies. An isolated group of touching bands may nevertheless carry a well-defined composite Chern number. Moreover, such contacts do not necessarily separate distinct Chern sectors. Analogous links between nodal crossings and Berry-curvature structure occur in electronic honeycomb altermagnets~\cite{ZhangAltFOP2026}. Of particular interest are the band contacts associated with exact flat bands, whose origin is examined in Sec.~\ref{sec:flat}.

\begin{figure*}[t]
\centering
\includegraphics[width=0.95\textwidth]{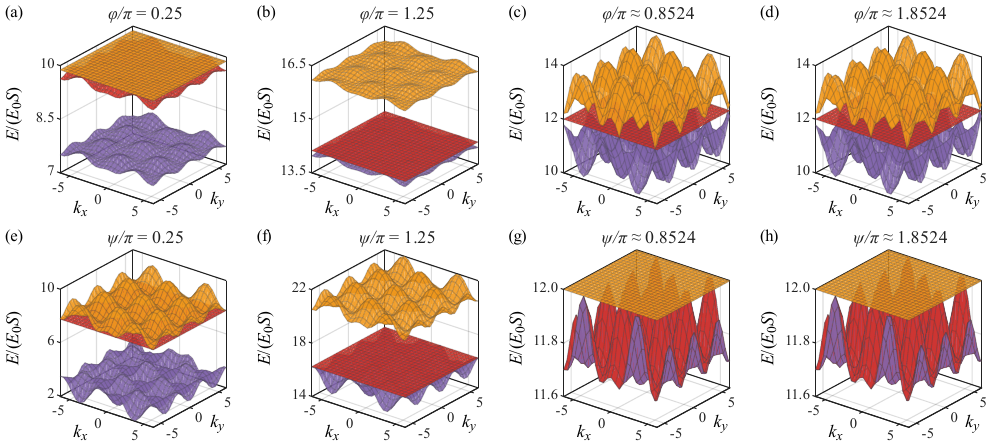}
\caption{Exact flat magnon bands from two exchange-cancellation mechanisms at $\bar{h}=12$. (a)--(d) Spectra on the $K$--$\Gamma$ cut at $\phi=\pi/4$, $5\pi/4$, $\chi$, and $\chi+\pi$, respectively; (e)--(h) spectra on the $\Gamma$--$\Gamma'$ cut at $\psi=\pi/4$, $5\pi/4$, $\chi$, and $\chi+\pi$, respectively, where $\chi=\pi-\arctan(1/2)$. Hopping cancellation ($\tau=0$) produces flat bands with $C_{\mathrm{fb}}=+1$ in (a), (b), (g), and (h), whereas pairing cancellation ($p=0$) gives flat bands with ill-defined individual Chern numbers in (c)--(f). Every flat branch touches another band; in (g) and (h), the two dispersive bands are also degenerate throughout the Brillouin zone. Energies are in units of $E_0S$, and $k_x,k_y$ are in units of $a^{-1}$. Displayed angle labels are rounded.}
\label{fig:flat}
\end{figure*}

\subsection{Exact flat bands and spectral isolation}\label{sec:flat}

Among the band contacts in Fig.~\ref{fig:phase}, those associated with exact flat bands occur when either normal hopping or anomalous pairing vanishes. As illustrated in Fig.~\ref{fig:flat}, the flat band can occupy either the middle or the highest positive-energy branch, depending on the exchange parameters. We establish their exact flatness from the characteristic polynomials and identify the underlying interference from the corresponding eigenvectors.

\subsubsection{Flat bands from pairing cancellation}
When $p=0$, anomalous pairing vanishes and the positive-energy spectrum is determined by the normal block $A_{\bm{k}}$. Its characteristic polynomial factorizes as
\begin{equation}
\det(\lambda I_3-A)=(\lambda-d)\bigl[(\lambda-d)(\lambda-e)-2\tau^2|f|^2\bigr].
\label{eq:flatdetP}
\end{equation}
The factor $(\lambda-d)$ gives an exactly flat band. The three positive-energy branches are
\begin{equation}
\epsilon_{\mathrm{fb}}=d,\qquad
\epsilon_\pm=\frac{d+e\pm\sqrt{(d-e)^2+8\tau^2|f|^2}}{2}.
\label{eq:pzero}
\end{equation}
For the flat mode, the hub amplitude vanishes and the rim amplitudes satisfy $f^*u_A+fu_C=0$. For $f\ne0$, the normalized particle spinor is $\bm u_{\mathrm{fb}}^{(p=0)}=(f,0,-f^*)^T/(\sqrt2|f|)$, with vanishing hole components.
The two rim amplitudes therefore cancel at the hub, as in dice-lattice tight-binding models and compact flat-band constructions~\cite{Wang2011,Flach2014,Morfonios2021}.

At the valleys $\mathbf{K},\mathbf{K}'$, however, $f=0$ and $A=\operatorname{diag}(d,e,d)$. The two rim states become degenerate, so the flat band touches a dispersive band; the contact is threefold when $Q=0$. Although the flat eigenvalue remains exact, the relative phase $-f/f^*$ between the rim amplitudes depends on the direction of approach to each valley. The flat-band projector therefore has no unique limit at these contacts, preventing an unambiguous individual Chern-number assignment~\cite{Rhim2019,Rhim2021}. These valley contacts appear in the right half of the upper row and the left half of the lower row of Fig.~\ref{fig:flat}.

\subsubsection{Flat bands from hopping cancellation}
A distinct flat-band mechanism emerges when normal hopping vanishes but anomalous pairing remains finite ($\tau=0$, $p\ne0$). The dynamical matrix separates into the subspaces $(a,c,b^\dagger)$ and $(b,a^\dagger,c^\dagger)$. Defining $z=pg_{\bm{k}}$ and $w=pg_{-\bm{k}}$, we obtain the first block and its characteristic polynomial
\begin{align}
\mathcal D_1&=\begin{pmatrix}d&0&z\\0&d&w\\-z^*&-w^*&-e\end{pmatrix},\nonumber\\
\det(\lambda I_3-\mathcal D_1)
&=(\lambda-d)\bigl[(\lambda-d)(\lambda+e)+R\bigr],
\label{eq:flatdetT}
\end{align}
where $R=|z|^2+|w|^2$. The complementary block provides the negative flat root and the particle--hole partners of the dispersive modes. Orthogonality of the three Fourier components gives $R=p^2(9-|f_{\bm{k}}|^2)$.
The positive energies, without assuming their order, are thus
\begin{equation}
\epsilon_{\mathrm{fb}}=d,\qquad
\epsilon_\pm=\frac{\sqrt{(d+e)^2-4R}\pm Q}{2}.
\label{eq:tzero}
\end{equation}
The flat-mode amplitudes obey $z^*u_A+w^*u_C=0$. For $R>0$, a normalized particle spinor is $\bm u_{\mathrm{fb}}^{(\tau=0)}=(w^*,0,-z^*)^T/\sqrt R$, with vanishing hole components.
Despite anomalous pairing, this eigenvector has no hole component because the pairing amplitudes from the two rims interfere destructively at the hub. At $\bm{\mathrm{\Gamma}}$, both $g_{\bm{k}}$ and $g_{-\bm{k}}$ vanish, leaving two degenerate rim states at energy $d$. Thus pairing cancellation enforces valley contacts, whereas hopping cancellation produces a contact at the zone center. Unlike the $p=0$ case, $g_{-\bm{k}}=-g_{\bm{k}}+O(|\bm{k}|^2)$ near $\bm{\mathrm{\Gamma}}$, so the normalized flat-band spinor approaches the rim-symmetric state $(1,0,1)^T/\sqrt2$ up to an overall phase, and its projector has a unique limit. For $p\ne0$, $R$ vanishes only at $\bm{\mathrm{\Gamma}}$, and this continuous extension permits an individual flat-band Chern number despite the contact. Using the gauge-invariant link-variable method~\cite{Fukui2005}, we obtain $C_{\mathrm{fb}}=+1$ for the extended projector. The hopping-cancellation spectra occupy the left half of the upper row and the right half of the lower row in Fig.~\ref{fig:flat}.

For the quadratic Hamiltonian to remain positive definite, both limits require $d,e>0$, together with $de>18\tau^2$ at $p=0$ or $de>9p^2$ at $\tau=0$. These conditions follow from $\max|f|^2=9$ and $\max R=9p^2$, in agreement with Table~\ref{tab:envelope}.

\subsubsection{Flat-band conditions and the isolation constraint}
Having identified two mechanisms for exact flatness, we locate their occurrence in exchange space before examining the general constraint on middle-band flatness. Along $K$--$\Gamma$, the angles $\phi=\pi/4,5\pi/4$ give $K=\Gamma$ and hence $\tau=0$. At $\phi=\chi,\chi+\pi$, with $\chi=\pi-\arctan(1/2) \approx 0.8524\pi$, the condition $K=-2\Gamma$ instead gives $p=Q=0$. The flat band then lies at $\epsilon=\bar{h}$ and meets both dispersive branches at the valleys. These four angles also occur among the prominent flat-band points of the star-lattice model~\cite{Zou2025}.

The roles are reversed along $\Gamma$--$\Gamma'$. At $\psi=\pi/4,5\pi/4$, we have $\Gamma'=\Gamma$ and $p=0$, whereas $\psi=\chi,\chi+\pi$ gives $\Gamma'=-\Gamma/2$ and $Q=\tau=0$. In the latter case, Eq.~\eqref{eq:tzero} reduces to
\begin{equation}
\epsilon_1=\epsilon_2=\sqrt{\bar{h}^2-p^2(9-|f|^2)},\qquad \epsilon_3=\bar{h}.
\label{eq:double}
\end{equation}
The lower two dispersive bands are degenerate throughout the Brillouin zone and meet the flat upper band at $\bm{\mathrm{\Gamma}}$. The two dispersive bands cannot be assigned separate Chern numbers, whereas the flat upper band retains a well-defined Chern number $C_{\mathrm{fb}}=+1$ through the continuous extension of its projector at the zone-center contact. As discussed in Sec.~\ref{sec:transport}, the transport response at these points must be evaluated using the degenerate subspace.

We next ask whether an isolated exactly flat middle band can exist away from the two cancellation conditions. This question can be settled without solving the full sixth-order characteristic polynomial. At $\bm{\mathrm{\Gamma}}$, the middle positive-energy eigenvalue is always $d$. If the middle band were exactly flat, $d$ would have to be an eigenvalue at every momentum. Evaluating the dynamical matrix at $(q_1,q_2)=(\pi/2,\pi)$ gives
\begin{equation}
\det[\mathcal D(\pi/2,\pi)-dI_6]=-48d^2\tau^2p^2.
\label{eq:necessaryflat}
\end{equation}
Since $d>0$ in the locally stable regime, an exactly flat middle band requires $\tau p=0$. Both possibilities, however, enforce the band contacts identified above. An isolated exactly flat middle band, including one with $C_2=-3$, is therefore excluded in the nearest-neighbor model. This constraint follows directly from the paired bosonic dynamical matrix, without relying on no-go arguments developed for number-conserving systems~\cite{ChenNoGo2014}. It applies specifically to the middle band and does not classify possible flat lowest or highest bands. The contacts in Fig.~\ref{fig:flat} are therefore consequences of the analytic flatness conditions rather than isolated numerical coincidences.

\begin{figure}[t]
\centering
\includegraphics[width=0.95\columnwidth]{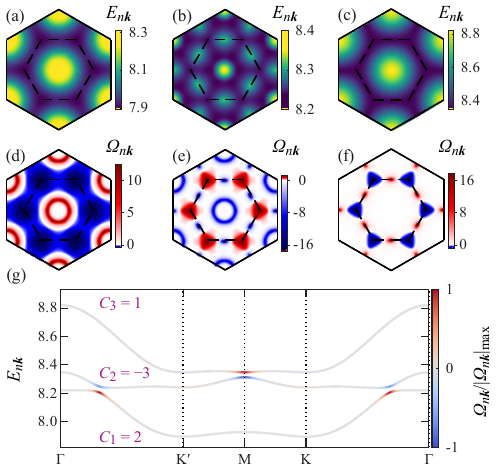}
\caption{Bulk magnon dispersions and Berry curvature in sector IV at $J=0$, $(K,\Gamma,\Gamma')/E_0\simeq(0,0.8570,-0.5153)$, and $\bar{h}=8$. (a)--(c) Dispersions $E_{n\bm{k}}/(E_0S)$ of the three positive-energy bands ($n=1,2,3$); (d)--(f) their corresponding Berry curvatures $\Omega_n(\bm{k})$; (g) band energies and Berry curvature along $\bm{\mathrm{\Gamma}}$--$\mathbf{K}'$--$\mathbf{M}$--$\mathbf{K}$--$\bm{\mathrm{\Gamma}}$. The ordered Chern tuple is $(2,-3,1)$. The dashed inner hexagon marks the first Brillouin zone, while the outer region includes repeated zones. In (g), curvature colors are normalized separately for each band.}
\label{fig:berry}
\end{figure}

\subsection{Bulk and edge signatures of high-Chern magnons}\label{sec:bulkedge}
The flat-band constraint established in Sec.~\ref{sec:flat} implies that an isolated high-Chern middle band must remain dispersive. We examine the bulk and edge signatures of sector IV in the $K$--$\Gamma$--$\Gamma'$ exchange subspace ($J=0$), characterized by $(C_1,C_2,C_3)=(2,-3,1)$.

For the bulk analysis, we choose the representative point $(K,\Gamma,\Gamma')/E_0\simeq(0,0.8570,-0.5153)$ at $\bar{h}=8$, above the local-stability threshold $\bar{h}_{\mathrm{loc}}\simeq2.236$. Figure~\ref{fig:berry}(a)--(c) shows the three positive-energy dispersions, and panels (d)--(f) their Berry curvatures. The middle band is relatively narrow but remains dispersive and separated from its neighbors. The strongly momentum-dependent curvatures contain contributions of opposite signs, while their Brillouin-zone integrals give $(C_1,C_2,C_3)=(2,-3,1)$. Panel (g) juxtaposes band energies and Berry curvature along $\bm{\mathrm{\Gamma}}$--$\mathbf{K}'$--$\mathbf{M}$--$\mathbf{K}$--$\bm{\mathrm{\Gamma}}$. The curvature peaks near closely spaced bands in Fig.~\ref{fig:berry}(g) are consistent with the inverse-square gap dependence in Eq.~\eqref{eq:kubo}.

To distinguish band isolation from a common energy window for edge modes, we define the direct gap $\Delta_n^{\mathrm{dir}}=\min_{\bm{k}}(E_{n+1,\bm{k}}-E_{n,\bm{k}})$ and global gap $\Delta_n^{\mathrm{glob}}=[\min_{\bm{k}}E_{n+1,\bm{k}}-\max_{\bm{k}}E_{n,\bm{k}}]_+$, where $[x]_+=\max(0,x)$. At the chosen point, $\Delta_1^{\mathrm{dir}}\simeq0.042E_0S$ and $\Delta_2^{\mathrm{dir}}\simeq0.035E_0S$, whereas $\Delta_1^{\mathrm{glob}}\simeq0.0174E_0S$ and $\Delta_2^{\mathrm{glob}}=0$. Thus all three Chern numbers are well defined, although only the first gap supports a global energy window for edge modes~\cite{Malki2019}. The middle-band width $W_2\simeq0.1096E_0S$ gives $\delta_2/W_2\simeq0.32$, where $\delta_2=\min(\Delta_1^{\mathrm{dir}},\Delta_2^{\mathrm{dir}})$. The $C_2=-3$ band is therefore not nearly flat relative to its band separation.

To examine how the bulk topology manifests itself at the boundaries, we consider a ribbon geometry at a second representative point in sector IV, $(K,\Gamma,\Gamma')/E_0\simeq(0.3416,0.7787,-0.5263)$, at $\bar{h}=6$. Both direct gaps and the first global gap are approximately $0.2061E_0S$, whereas the second global gap is absent. 

\begin{figure}[t]
\centering
\includegraphics[width=0.95\columnwidth]{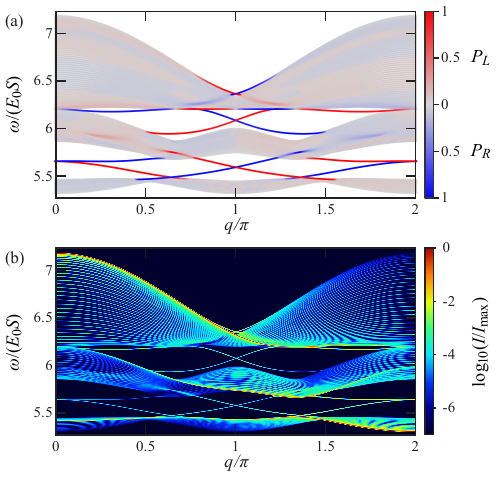}
\caption{Chiral edge modes and coherent spin-trace spectral weight in sector IV at $J=0$, $(K,\Gamma,\Gamma')/E_0\simeq(0.3416,0.7787,-0.5263)$, and $\bar{h}=6$. The ribbon contains 64 complete $ABC$ rows, with periodic boundary conditions along $\bm a_1-\bm a_2$ and open boundaries along $\bm a_2$. (a) Ribbon spectrum, with red and blue indicating the localization weights $P_L$ and $P_R$ on opposite edges, respectively, evaluated over the outer three rows ($0\le P_{L,R}\le1$). (b) Coherent zero-temperature spin-trace dynamical structure factor of the same modes, plotted as $\log_{10}(I/I_{\max})$ and clipped at $-7$, with Gaussian broadening $\sigma=0.0015E_0S$. Both panels use exchange-field-compensated boundaries, without self-consistent relaxation of edge spins.}
\label{fig:edge}
\end{figure}

Figure~\ref{fig:edge}(a) shows a ribbon with 64 complete $ABC$ rows, periodic along $\bm a_1-\bm a_2$ and open along $\bm a_2$, at momentum $q=\bm{k}\cdot(\bm a_1-\bm a_2)$.
To cancel torques from missing bonds and preserve the bulk quadratic on-site terms, we use the compensated boundary field $\bm h_i^{\mathrm{comp}}=h\bm{n}-S\sum_{j\,\mathrm{missing}}\mathsf J_{ij}\bm{n}$, with the Zeeman convention $-\bm h_i\cdot\bm S_i$.
This compensated boundary is not a self-consistently relaxed magnetic edge. For particle and hole amplitudes $u_{i\nu}$ and $v_{i\nu}$, the localization weight is
\begin{equation}
P_{L,R}(\nu,q)=\frac{\sum_{i\in L,R}(|u_{i\nu}|^2+|v_{i\nu}|^2)}{\sum_i(|u_{i\nu}|^2+|v_{i\nu}|^2)},
\label{eq:edgeweight}
\end{equation}
where $L$ and $R$ contain the outer three $ABC$ rows at opposite edges. These positive localization weights, shown in Fig.~\ref{fig:edge}(a), are distinct from the signed Bogoliubov norm.

Figure~\ref{fig:edge}(a) shows two co-propagating crossings on each edge within the first global gap, with opposite directions on opposite boundaries, consistent with $\mathcal C_1=C_1=2$ and bulk--boundary correspondence~\cite{Hasan2010,Qi2011,Shindou2013,Mook2014}. At $q=\pi$, two localized levels are separated from the projected bulk spectrum by $0.1485E_0S$ and $0.0871E_0S$; shifting the longitudinal edge field by $0.0500E_0S$ leaves the first-gap crossing count unchanged. Although $\mathcal C_2=C_1+C_2=-1$, the lack of a second global gap precludes an independent edge-mode count there. The middle-band value $C_2=-3$ is instead established by the bulk Berry curvature.

Beyond their spatial localization, the spectroscopic visibility of these modes is characterized by the coherent zero-temperature spin-trace dynamical structure factor shown in Fig.~\ref{fig:edge}(b)~\cite{Toth2015},
\begin{align}
I(q,E)&=\sum_\nu\sum_{\alpha=x,y,z}|F_\nu^\alpha(q)|^2\delta_\sigma(E-E_\nu(q)),\nonumber\\
F_\nu^\alpha(q)&=\sum_{\ell,\mu}e^{-i\bm{k}\cdot\bm r_{\ell\mu}}\langle0|S_{\ell\mu}^\alpha|\nu,q\rangle.
\label{eq:DSF}
\end{align}
Here $\ell$ and $\mu$ label transverse cells and sublattices, $\bm r_{\ell\mu}$ is the physical site position, and $\delta_\sigma$ is a normalized Gaussian. For the spectral intensity, we take $\bm{k}$ along the periodic direction of the ribbon. Unlike the localization weights in panel (a), the intensity in panel (b) depends on coherent spin matrix elements. Their interference can suppress the signal of a strongly localized edge mode, showing that edge localization does not guarantee spectroscopic visibility. This spin trace is not a complete neutron-scattering cross section.
The high-Chern sector thus combines a dispersive $C_2=-3$ band with first-gap chiral edge modes governed by $C_1=2$.

\begin{figure*}[t]
\centering
\includegraphics[width=0.95\textwidth]{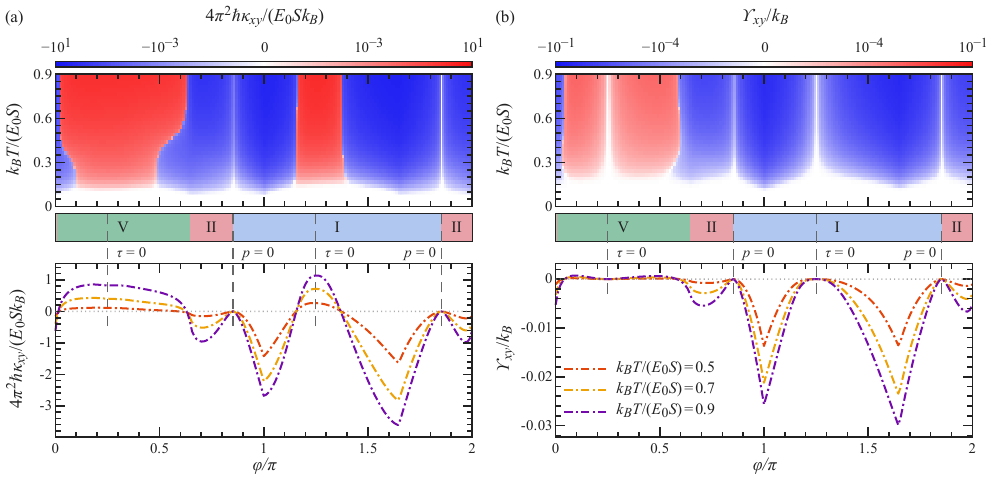}
\caption{Transverse transport along the $K$--$\Gamma$ cut ($J=\Gamma'=0$, $S=1$), with $\bar{h}=\bar{h}_{\mathrm{loc}}+1$. (a) Dimensionless thermal Hall conductivity $4\pi^2\hbar\kappa_{xy}/(E_0Sk_B)$; (b) spin Nernst coefficient $\Upsilon_{xy}/k_B$. The upper color maps use signed-logarithmic scales (linear below $10^{-6}$), and the lower curves show $k_BT/(E_0S)=0.5,0.7,0.9$ on linear scales. The central strip in each panel reproduces the corresponding portion of the Chern-sector diagram in Fig.~\ref{fig:phase}(a), for comparison with the transport zeros and sector boundaries. At $K=\Gamma$ ($\tau=0$), only the Nernst coefficient vanishes; at $K=-2\Gamma$ ($p=0$), both coefficients vanish. Values at band contacts are included.}
\label{fig:KGtransport}
\end{figure*}

\begin{figure*}[t]
\centering
\includegraphics[width=0.95\textwidth]{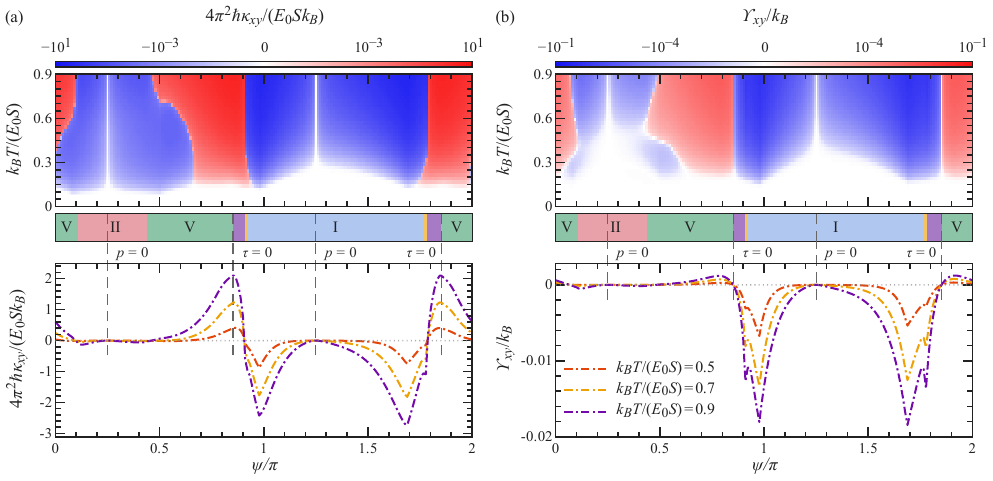}
\caption{Transverse transport along the $\Gamma$--$\Gamma'$ cut ($J=K=0$), with $\bar{h}=\bar{h}_{\mathrm{loc}}+1$. (a) Dimensionless thermal Hall conductivity $4\pi^2\hbar\kappa_{xy}/(E_0Sk_B)$; (b) spin Nernst coefficient $\Upsilon_{xy}/k_B$. Color scales and temperature cuts follow Fig.~\ref{fig:KGtransport}. The central strip in each panel reproduces the corresponding portion of the Chern-sector diagram in Fig.~\ref{fig:phase}(b), making the sector changes directly comparable with the transport response. At $\psi=\chi,\chi+\pi$ ($\tau=0$), the Nernst coefficient changes sign while the Hall coefficient remains finite; these contacts border sector IV. At $\psi=\pi/4,5\pi/4$ ($p=0$), both responses vanish without a change of Chern sector.}
\label{fig:GGtransport}
\end{figure*}

\subsection{Thermal Hall and spin Nernst responses}\label{sec:transport}
Beyond their effects on magnon topology and flatness, the two exchange-cancellation mechanisms impose distinct constraints on transverse heat and spin transport. To compare the two exchange cuts within the locally stable polarized regime, we follow the field-offset prescription of Ref.~\cite{Zou2025} and take
\begin{equation}
 \bar{h}(x)=\bar{h}_{\mathrm{loc}}(x)+1,
 \quad x=\phi\ \text{or}\ \psi.
\label{eq:path}
\end{equation}
Thus the field varies with the exchange angle, whereas the temperature sweeps in Appendix~\ref{app:temperature} keep the field and couplings fixed. Figures~\ref{fig:KGtransport} and \ref{fig:GGtransport} compare the responses along the two representative exchange cuts over $0<k_BT/(E_0S)\le0.9$, including curves at $k_BT/(E_0S)=0.5$, $0.7$, and $0.9$. We present the results in terms of $4\pi^2\hbar\kappa_{xy}/(E_0Sk_B)$ and $\Upsilon_{xy}/k_B$. At band contacts, we evaluate the combined degenerate-subspace response rather than applying the singular nondegenerate single-band formula. Shifted meshes and occupation-weighted subspace traces give well-defined contact values, including the everywhere-degenerate pair of Eq.~\eqref{eq:double}.

We first consider pairing cancellation ($p=0$). The remaining normal block obeys $A_{\bm{k}}^*=A_{-\bm{k}}$: its Bose weights are even under momentum reversal, while the transverse curvatures are odd. Consequently, $\kappa_{xy}=\Upsilon_{xy}=0$, consistent with the valley-contact flat band of Sec.~\ref{sec:flat}. This occurs at $\phi=\chi,\chi+\pi$ ($\chi=\pi-\arctan(1/2)$) on the $K$--$\Gamma$ cut, where $K=-2\Gamma$, and at $\psi=\pi/4,5\pi/4$ on the $\Gamma$--$\Gamma'$ cut, where $\Gamma'=\Gamma$. Both coefficients touch zero on the two cuts. On the former cut, they approach these points from the same negative sign at the displayed temperatures despite different neighboring Chern sectors; on the latter, the adjacent Chern tuple remains unchanged.

Hopping cancellation, by contrast, imposes a different transport constraint. When $\tau=0$ and $p\ne0$, the momentum dependence of $\mathcal H_{\bm{k}}$ resides entirely in the particle--hole off-diagonal blocks, so $\{\eta,\mathcal V_\mu\}=0$ and the symmetrized spin-current vertex in Eq.~\eqref{eq:spin_current} vanishes. Therefore $\Upsilon_{xy}=0$ for the chosen spin-current definition, although $\kappa_{xy}$ can remain finite. On the $K$--$\Gamma$ cut, these points occur at $\phi=\pi/4,5\pi/4$ ($K=\Gamma$), with Hall values $4\pi^2\hbar\kappa_{xy}/(E_0Sk_B)\simeq0.8275$ and $1.1409$ at $k_BT/(E_0S)=0.9$. On the $\Gamma$--$\Gamma'$ cut, they occur at $\psi=\chi,\chi+\pi$ ($\Gamma'=-\Gamma/2$), where $Q=\tau=0$. The lower positive-energy pair is degenerate throughout the Brillouin zone [Eq.~\eqref{eq:double}], and its individual Chern numbers are undefined at these points. The degenerate-subspace calculation yields $4\pi^2\hbar\kappa_{xy}/(E_0Sk_B)\simeq2.0951$ at both contacts for $k_BT/(E_0S)=0.9$.

The surviving thermal Hall response at $\tau=0$ can be traced to the phase structure of anomalous pairing. With $p_\gamma=p\zeta_\gamma$, the oriented $x$--$z$ rhombus in Fig.~\ref{fig:model}(a) gives
\begin{equation}
\mathcal W_\diamond=(p_xp_z^*)^2=p^4\zeta,\quad
\arg\mathcal W_\diamond=\frac{2\pi}{3}\pmod{2\pi}.
\label{eq:loopphase}
\end{equation}
Under a site-dependent rephasing, the endpoint phases cancel in $\mathcal W_\diamond$, so the pairing amplitudes cannot all be made real.
This phase structure also enters the Bloch eigenvectors. Using $z=pg_{\bm{k}}$ and $w=pg_{-\bm{k}}$ introduced in Sec.~\ref{sec:flat}, the flat mode at $\tau=0$ has no hole component, with particle spinor $\bm u_{\mathrm{fb}}\propto(w^*,0,-z^*)^T$. On the $K$--$\Gamma$ cut, an expansion about the $\mathbf{K}$ valley, $\bm{k}=\mathbf{K}+\bm q$, with bond length set to unity, gives $z(\mathbf{K})=3p$, $w(\mathbf{K})=0$, and $w(\mathbf{K}+\bm q)/z(\mathbf{K}+\bm q)\simeq(q_x+iq_y)/2$. To linear order, the normalized spinor becomes $\bm u_{\mathrm{fb}}\simeq[(q_x-iq_y)/2,0,-1]^T$. Its momentum derivatives yield $\operatorname{Im}\langle\partial_{q_x}\bm u_{\mathrm{fb}}|\partial_{q_y}\bm u_{\mathrm{fb}}\rangle=-1/4$, giving $\Omega_{\mathrm{fb}}(\mathbf{K})=1/2$ in the curvature convention of Eq.~\eqref{eq:kubo}. Inversion symmetry gives the same curvature at $\mathbf{K}'$. Thus anomalous pairing produces nontrivial eigenvector geometry even when normal hopping vanishes, consistent with the nonzero flat-band Chern number found in Sec.~\ref{sec:flat}.
A nonzero local curvature does not by itself determine $\kappa_{xy}$. The finite response in Fig.~\ref{fig:KGtransport} follows from the full Bose-weighted integral in Eq.~\eqref{eq:hall}, whose contributions are not symmetry-forced to cancel. The surviving Hall response at $\tau=0$ thus complements the symmetry-based understanding of magnon thermal Hall transport driven by symmetric anisotropic exchange~\cite{ZhouNiuGao2026}. By contrast, the hopping-cancellation Hall response vanishes in the star-lattice counterpart~\cite{Zou2025}.

Although hopping cancellation enforces a vanishing spin Nernst coefficient on both cuts, its behavior near these zeros differs. Along the $K$--$\Gamma$ cut, the coefficient retains the same sign on either side (positive near $\pi/4$, negative near $5\pi/4$), with no Chern-sector change across the contacts. Along the $\Gamma$--$\Gamma'$ cut, $\Upsilon_{xy}$ changes sign from positive to negative at $\chi$ and from negative to positive at $\chi+\pi$, with neighboring sectors changing V$\to$IV and IV$\to$V, respectively. The algebraic vertex cancellation fixes the Nernst zero, but whether the coefficient touches or crosses zero depends on the exchange path.

The thermal Hall maxima, on the other hand, are not pinned to the flat-band angles. For example, on the first lobe of the $\Gamma$--$\Gamma'$ cut, the sampled maximum shifts from $\psi/\pi\simeq0.864$ to $0.858$ as $k_BT/(E_0S)$ increases from $0.5$ to $0.7$, while $\chi/\pi\simeq0.8524$ is fixed.

These results distinguish the exchange-enforced transport zeros from the sign behavior near these zeros and the positions of the thermal Hall maxima. While the cancellation conditions impose exact constraints on the transverse responses, neither the occurrence of sign reversals nor the Hall maxima are uniquely determined by the flat-band conditions. Temperature-induced sign reversals at fixed exchange parameters and unchanged band topology, together with the limitations of the harmonic description, are discussed in Appendix~\ref{app:temperature}.

\section{Conclusion}
Using linear spin-wave theory, we have investigated magnon topology, exact flatness, and transverse transport in the locally stable $[111]$-polarized dice-lattice $J$--$K$--$\Gamma$--$\Gamma'$ model. We identify five Chern sectors along representative exchange cuts, including $(2,-3,1)$, which can arise from symmetric off-diagonal exchanges alone. At representative points in this sector, positive direct gaps isolate the dispersive middle band despite the absence of a second global gap. In a compensated ribbon, two co-propagating edge channels per boundary in the first global gap reflect $C_1=2$, while their spectroscopic visibility depends on coherent spin matrix elements.

An exactly flat middle band requires $\tau p=0$, as established from the bosonic dynamical-matrix determinant. Both cancellations enforce band contacts, precluding spectral isolation in the nearest-neighbor model. When only one amplitude vanishes, pairing cancellation yields a singular flat-band projector, whereas hopping cancellation gives a well-defined Chern number $C_{\mathrm{fb}}=+1$ through continuous extension of the projector. Thus an isolated high-Chern middle band must remain dispersive, even though a touching flat band can be topologically nontrivial.

These cancellation mechanisms also impose distinct transport constraints. Pairing cancellation eliminates both thermal Hall and conventional spin Nernst responses, whereas hopping cancellation forces only the latter to vanish. A nontrivial gauge-invariant pairing phase permits finite thermal Hall transport at hopping cancellation, in contrast to the star-lattice counterpart~\cite{Zou2025}. While hopping cancellation fixes the zero of the spin Nernst coefficient, whether it touches or crosses zero depends on the exchange path. Moreover, temperature alone can induce sign reversals without changing band topology. These findings demonstrate that magnon topology and flatness do not uniquely determine transverse transport, for which current operators and thermal occupations play distinct roles.

\section*{Declarations}
The authors declare that they have no competing interests and there are no conflicts.

\begin{acknowledgments}
We thank Zixuan Zou for her previous contributions to the computational code. This work was supported by the National Natural Science Foundation of China (Grant Nos. 12674185 and 12304176) and the Beijing National Laboratory for Condensed Matter Physics (Grant No. 2025BNL-CMPKF02). The computations were partially supported by the High Performance Computing Platform of Nanjing University of Aeronautics and Astronautics (NUAA).
\end{acknowledgments}

\begin{figure}[!t]
\centering
\includegraphics[width=0.95\columnwidth]{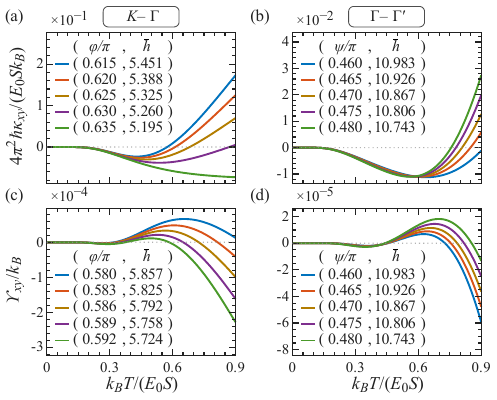}
\caption{Temperature dependence of the transverse responses at fixed couplings and field. The left and right columns correspond to the $K$--$\Gamma$ and $\Gamma$--$\Gamma'$ cuts, respectively. The upper panels show the dimensionless thermal Hall conductivity $4\pi^2\hbar\kappa_{xy}/(E_0Sk_B)$, and the lower panels show the spin Nernst coefficient $\Upsilon_{xy}/k_B$. Each curve uses a fixed field $\bar{h}=\bar{h}_{\mathrm{loc}}+1$, specified in the legend. The two $K$--$\Gamma$ panels use different sets of exchange angles, whereas the $\Gamma$--$\Gamma'$ panels share the same five Hamiltonians. All parameter sets lie in Chern sector V, $(0,-1,1)$.}
\label{fig:temperature}
\end{figure}

\appendix
\section{Temperature-induced sign reversals}\label{app:temperature}
The exchange-angle scans in Sec.~\ref{sec:transport} identify transport zeros associated with the cancellation of normal hopping or anomalous pairing. A complementary question is whether the transverse responses can reverse sign without changing the underlying Hamiltonian or its band topology. To address this, we examine their temperature dependence at fixed exchange parameters and magnetic field, as shown in Fig.~\ref{fig:temperature}. The field for each curve is selected using $\bar{h}=\bar{h}_{\mathrm{loc}}+1$ and then held fixed. All 15 parameter sets belong to Chern sector V, $(0,-1,1)$.

As illustrated in Fig.~\ref{fig:temperature}, both the thermal Hall and spin Nernst responses can change sign upon varying temperature alone. The reversal temperatures depend on the exchange parameters and need not coincide for the two responses; the spin Nernst coefficient can even reverse sign more than once for a fixed Hamiltonian. These changes occur without band-gap closure or a change in Chern numbers, distinguishing them from topological transitions and the exchange-enforced transport zeros discussed in Sec.~\ref{sec:transport}.

The underlying mechanism is the temperature-dependent competition among contributions from different magnon bands and momenta. Within linear spin-wave theory, the spectrum and Berry curvature remain fixed along each scan, while the Bose occupation factors redistribute their relative weights. For example, near the thermal Hall zero at $\phi/\pi=0.630$ and $k_BT/(E_0S)\simeq0.8712$, the three band contributions to $4\pi^2\hbar\kappa_{xy}/(E_0Sk_B)$ are approximately $(-0.0837,\,2.157,\,-2.073)$ and nearly cancel. The additional spin-current weighting produces a different balance in the Nernst response. The role of holelike modes in distinguishing spin and heat transport has also been examined in Kitaev ferromagnets~\cite{Hopfner2025}. Thus the temperature-induced zeros arise from competing thermally weighted contributions, rather than from the flat-band cancellation conditions $p=0$ or $\tau=0$.

The sign-reversal trends are reproduced by shifted momentum meshes and independent band-sum checks. Nevertheless, the harmonic approximation is subject to spin fluctuations and magnon interactions. Two-magnon decay is kinematically allowed at selected parameters, although decay rates have not been calculated~\cite{Zhitomirsky2013}. These sign reversals should therefore be regarded as predictions of linear spin-wave theory rather than quantitative estimates for specific materials.

\clubpenalty=10000
\widowpenalty=10000


\begin{thebibliography}{99}
\bibitem{Chisnell2015} R. Chisnell, J. S. Helton, D. E. Freedman, D. K. Singh, R. I. Bewley, D. G. Nocera, and Y. S. Lee, Topological magnon bands in a kagome lattice ferromagnet, \hcite{10.1103/physrevlett.115.147201}{Phys. Rev. Lett. \textbf{115}(14), 147201 (2015)}.
\bibitem{McClartyReview2022} P. A. McClarty, Topological magnons: A review, \hcite{10.1146/annurev-conmatphys-031620-104715}{Annu. Rev. Condens. Matter Phys. \textbf{13}(1), 171 (2022)}.
\bibitem{Czajka2023} P. Czajka, T. Gao, M. Hirschberger, P. Lampen-Kelley, A. Banerjee, N. Quirk, D. G. Mandrus, S. E. Nagler, and N. P. Ong, Planar thermal Hall effect of topological bosons in the Kitaev magnet $\alpha$-$\mathrm{RuCl}_3$, \hcite{10.1038/s41563-022-01397-w}{Nat. Mater. \textbf{22}(1), 36 (2023)}.
\bibitem{ZhangNatMater2025} Y. Zhang, L. Qiu, J. Chen, S. Wu, H. Wang, I. A. Malik, M. Cai, M. Wu, P. Gao, C. Hua, W. Yu, J. Xiao, Y. Jiang, H. Yu, K. Shen, and J. Zhang, Switchable long-distance propagation of chiral magnonic edge states, \hcite{10.1038/s41563-024-02065-x}{Nat. Mater. \textbf{24}(1), 69 (2025)}.
\bibitem{BaiPRL2026} Y. Bai, Z. Chen, B. Huang, Y. Dai, and C. Niu, Magnon Chern insulator in two-dimensional fully compensated ferrimagnetic heterostructures, \hcite{10.1103/wh99-b81w}{Phys. Rev. Lett. \textbf{137}(17), 176601 (2026)}.
\bibitem{McClarty2018} P. A. McClarty, X.-Y. Dong, M. Gohlke, J. G. Rau, F. Pollmann, R. Moessner, and K. Penc, Topological magnons in Kitaev magnets at high fields, \hcite{10.1103/physrevb.98.060404}{Phys. Rev. B \textbf{98}(6), 060404(R) (2018)}.
\bibitem{Joshi2018} D. G. Joshi, Topological excitations in the ferromagnetic Kitaev-Heisenberg model, \hcite{10.1103/physrevb.98.060405}{Phys. Rev. B \textbf{98}(6), 060405(R) (2018)}.
\bibitem{ZhouNiuGao2026} J. Zhou, Q. Niu, and Y. Gao, Magnon thermal Hall effect induced by symmetric exchange interaction, \hcite{10.1103/rh6p-7qq4}{Phys. Rev. B \textbf{113}(6), L060407 (2026)}.
\bibitem{Chern2021} L. E. Chern, E. Z. Zhang, and Y. B. Kim, Sign structure of thermal Hall conductivity and topological magnons for in-plane field polarized Kitaev magnets, \hcite{10.1103/physrevlett.126.147201}{Phys. Rev. Lett. \textbf{126}(14), 147201 (2021)}.
\bibitem{ZhangChern2021} E. Z. Zhang, L. E. Chern, and Y. B. Kim, Topological magnons for thermal Hall transport in frustrated magnets with bond-dependent interactions, \hcite{10.1103/PhysRevB.103.174402}{Phys. Rev. B \textbf{103}(17), 174402 (2021)}.
\bibitem{Zhang2021} L.-C. Zhang, F. Zhu, D. Go, F. R. Lux, F. J. dos Santos, S. Lounis, Y. Su, S. Bl\"ugel, and Y. Mokrousov, Interplay of Dzyaloshinskii--Moriya and Kitaev interactions for magnonic properties of Heisenberg--Kitaev honeycomb ferromagnets, \hcite{10.1103/PhysRevB.103.134414}{Phys. Rev. B \textbf{103}(13), 134414 (2021)}.
\bibitem{Chern2024} L. E. Chern and C. Castelnovo, Topological phase diagrams of in-plane field polarized Kitaev magnets, \hcite{10.1103/physrevb.109.l180407}{Phys. Rev. B \textbf{109}(18), L180407 (2024)}.
\bibitem{LiZhao2025} X. Li, J. Zhao, J. Li, and Q. Luo, Successive topological phase transitions in two distinct spin-flop phases on the honeycomb lattice, \hcite{10.1103/PhysRevB.111.064416}{Phys. Rev. B \textbf{111}(6), 064416 (2025)}.
\bibitem{Mosadeq2025} H. Mosadeq and M.-H. Zare, Unveiling non-Kitaev interactions and field-angle dependence in topological magnon transport of $\alpha$-$\mathrm{RuCl}_3$, \hcite{10.15302/frontphys.2025.055200}{Front. Phys. \textbf{20}(5), 055200 (2025)}.
\bibitem{KenChen2024} K. Chen, Q. Luo, B. Xi, H.-G. Luo, and J. Zhao, Topological phase transitions and thermal Hall effect in a noncollinear spin texture, \hcite{10.1103/PhysRevB.109.174415}{Phys. Rev. B \textbf{109}(17), 174415 (2024)}.
\bibitem{Zhuo2021} F. Zhuo, H. Li, and A. Manchon, Topological phase transition and thermal Hall effect in kagome ferromagnets, \hcite{10.1103/physrevb.104.144422}{Phys. Rev. B \textbf{104}(14), 144422 (2021)}.
\bibitem{LiKagome2023} K. Li, Topological magnons in Kitaev magnets with finite Dzyaloshinskii--Moriya interaction at high field, \hcite{10.1088/0256-307X/40/2/027502}{Chin. Phys. Lett. \textbf{40}(2), 027502 (2023)}.
\bibitem{Zhuo2024} F. Zhuo, J. Kang, Z. Cheng, and A. Manchon, Topological band engineering and tunable thermal Hall effect in trimerized Lieb lattice ferromagnets, \hcite{10.1103/PhysRevB.109.054412}{Phys. Rev. B \textbf{109}(5), 054412 (2024)}.
\bibitem{Zou2025} Z. Zou and Q. Luo, High Chern numbers and topological flat bands in high-field polarized Kitaev magnets on the star lattice, \hcite{10.1103/wf94-z249}{Phys. Rev. B \textbf{112}(5), 054409 (2025)}.
\bibitem{Dora2011} B. D\'{o}ra, J. Kailasvuori, and R. Moessner, Lattice generalization of the Dirac equation to general spin and the role of the flat band, \hcite{10.1103/physrevb.84.195422}{Phys. Rev. B \textbf{84}(19), 195422 (2011)}.
\bibitem{Raoux2014} A. Raoux, M. Morigi, J.-N. Fuchs, F. Pi\'{e}chon, and G. Montambaux, From dia- to paramagnetic orbital susceptibility of massless fermions, \hcite{10.1103/physrevlett.112.026402}{Phys. Rev. Lett. \textbf{112}(2), 026402 (2014)}.
\bibitem{Saleem2025} L. Saleem, H. M. Abdullah, U. Schwingenschl\"{o}gl, and A. Manchon, Thermal transport properties of magnons on the $\alpha$-$T_3$ lattice, \hcite{10.1103/physrevb.111.024416}{Phys. Rev. B \textbf{111}(2), 024416 (2025)}.
\bibitem{Luo2026} D. Luo, Z. Yuan, and Y. Liu, Magnon topological phase transition in an $\alpha$-$T_3$ antiferromagnet, \hcite{10.1103/mvwd-c7ly}{Phys. Rev. B \textbf{113}(22), 224405 (2026)}.
\bibitem{Debnath2025} S. Debnath and S. Basu, Magnons on a dice lattice: Topological features and transport properties, \hcite{10.1103/physrevb.111.155418}{Phys. Rev. B \textbf{111}(15), 155418 (2025)}.
\bibitem{Leykam2018} D. Leykam, A. Andreanov, and S. Flach, Artificial flat band systems: From lattice models to experiments, \hcite{10.1080/23746149.2018.1473052}{Adv. Phys. X \textbf{3}(1), 1473052 (2018)}.
\bibitem{ZhouFOP2025} X. Zhou, W. Zhang, and X. Zhang, Anyonic topological flat bands, \hcite{10.15302/frontphys.2025.024205}{Front. Phys. \textbf{20}(2), 024205 (2025)}.
\bibitem{ChenNoGo2014} L. Chen, T. Mazaheri, A. Seidel, and X. Tang, The impossibility of exactly flat non-trivial Chern bands in strictly local periodic tight binding models, \hcite{10.1088/1751-8113/47/15/152001}{J. Phys. A: Math. Theor. \textbf{47}(15), 152001 (2014)}.
\bibitem{Rhim2019} J.-W. Rhim and B.-J. Yang, Classification of flat bands according to the band-crossing singularity of Bloch wave functions, \hcite{10.1103/physrevb.99.045107}{Phys. Rev. B \textbf{99}(4), 045107 (2019)}.
\bibitem{Rhim2021} J.-W. Rhim and B.-J. Yang, Singular flat bands, \hcite{10.1080/23746149.2021.1901606}{Adv. Phys. X \textbf{6}(1), 1901606 (2021)}.
\bibitem{KondoReview2020} H. Kondo, Y. Akagi, and H. Katsura, Non-Hermiticity and topological invariants of magnon Bogoliubov--de Gennes systems, \hcite{10.1093/ptep/ptaa151}{Prog. Theor. Exp. Phys. \textbf{2020}(12), 12A104 (2020)}.
\bibitem{Chaudhary2021} G. Chaudhary, M. Levin, and A. A. Clerk, Simple approach to characterizing band topology in bosonic pairing Hamiltonians, \hcite{10.1103/physrevb.103.214306}{Phys. Rev. B \textbf{103}(21), 214306 (2021)}.
\bibitem{Neumann2022} R. R. Neumann, A. Mook, J. Henk, and I. Mertig, Thermal Hall effect of magnons in collinear antiferromagnetic insulators: Signatures of magnetic and topological phase transitions, \hcite{10.1103/physrevlett.128.117201}{Phys. Rev. Lett. \textbf{128}(11), 117201 (2022)}.
\bibitem{ZhangReview2024} X.-T. Zhang, Y. H. Gao, and G. Chen, Thermal Hall effects in quantum magnets, \hcite{10.1016/j.physrep.2024.03.004}{Phys. Rep. \textbf{1070}, 1 (2024)}.
\bibitem{Hopfner2025} Y. H\"{o}pfner, I. Mertig, and R. R. Neumann, Sign changes in heat, spin, and orbital magnon transport coefficients in Kitaev ferromagnets, \hcite{10.1103/physrevb.111.214404}{Phys. Rev. B \textbf{111}(21), 214404 (2025)}.
\bibitem{KoyamaNasu2025} S. Koyama and J. Nasu, Formulation of the spin Nernst effect for spin-nonconserving insulating magnets, \hcite{10.1103/8xgc-d9ch}{Phys. Rev. B \textbf{112}(1), 014447 (2025)}.
\bibitem{Lu2024} B. Lu, B. Ma, Y. Yu, and G. Chen, Spin Nernst effects of linear flavor-waves in quantum paramagnets, \hcite{10.1103/PhysRevB.110.235109}{Phys. Rev. B \textbf{110}(23), 235109 (2024)}.
\bibitem{Esaki2025} N. Esaki, Y. Akagi, K. Penc, and H. Katsura, Spin Nernst and thermal Hall effects of topological triplons in quantum dimer magnets on the maple-leaf and star lattices, \hcite{10.1103/1yv1-wtx8}{Phys. Rev. B \textbf{112}(13), 134435 (2025)}.
\bibitem{CuiFOP2023} Q. Cui, L. Wang, Y. Zhu, J. Liang, and H. Yang, Magnetic anisotropy, exchange coupling and Dzyaloshinskii--Moriya interaction of two-dimensional magnets, \hcite{10.1007/s11467-022-1217-7}{Front. Phys. \textbf{18}(1), 13602 (2023)}.
\bibitem{Toth2015} S. Toth and B. Lake, Linear spin wave theory for single-$Q$ incommensurate magnetic structures, \hcite{10.1088/0953-8984/27/16/166002}{J. Phys.: Condens. Matter \textbf{27}(16), 166002 (2015)}.
\bibitem{Colpa1978} J. H. P. Colpa, Diagonalization of the quadratic boson Hamiltonian, \hcite{10.1016/0378-4371(78)90160-7}{Physica A \textbf{93}(3--4), 327 (1978)}.
\bibitem{Shindou2013} R. Shindou, R. Matsumoto, S. Murakami, and J.-i. Ohe, Topological chiral magnonic edge mode in a magnonic crystal, \hcite{10.1103/physrevb.87.174427}{Phys. Rev. B \textbf{87}(17), 174427 (2013)}.
\bibitem{Lein2019} M. Lein and K. Sato, Krein-Schr\"{o}dinger formalism of bosonic Bogoliubov--de Gennes and certain classical systems and their topological classification, \hcite{10.1103/physrevb.100.075414}{Phys. Rev. B \textbf{100}(7), 075414 (2019)}.
\bibitem{Peano2016} V. Peano, M. Houde, C. Brendel, F. Marquardt, and A. A. Clerk, Topological phase transitions and chiral inelastic transport induced by the squeezing of light, \hcite{10.1038/ncomms10779}{Nat. Commun. \textbf{7}(1), 10779 (2016)}.
\bibitem{Matsumoto2014} R. Matsumoto, R. Shindou, and S. Murakami, Thermal Hall effect of magnons in magnets with dipolar interaction, \hcite{10.1103/physrevb.89.054420}{Phys. Rev. B \textbf{89}(5), 054420 (2014)}.
\bibitem{Xiao2010} D. Xiao, M.-C. Chang, and Q. Niu, Berry phase effects on electronic properties, \hcite{10.1103/revmodphys.82.1959}{Rev. Mod. Phys. \textbf{82}(3), 1959 (2010)}.
\bibitem{Fukui2005} T. Fukui, Y. Hatsugai, and H. Suzuki, Chern numbers in discretized Brillouin zone: Efficient method of computing (spin) Hall conductances, \hcite{10.1143/jpsj.74.1674}{J. Phys. Soc. Jpn. \textbf{74}(6), 1674 (2005)}.
\bibitem{Matsumoto2011} R. Matsumoto and S. Murakami, Theoretical prediction of a rotating magnon wave packet in ferromagnets, \hcite{10.1103/physrevlett.106.197202}{Phys. Rev. Lett. \textbf{106}(19), 197202 (2011)}.
\bibitem{Matsumoto2011B} R. Matsumoto and S. Murakami, Rotational motion of magnons and the thermal Hall effect, \hcite{10.1103/physrevb.84.184406}{Phys. Rev. B \textbf{84}(18), 184406 (2011)}.
\bibitem{Murakami2017} S. Murakami and A. Okamoto, Thermal Hall effect of magnons, \hcite{10.7566/jpsj.86.011010}{J. Phys. Soc. Jpn. \textbf{86}(1), 011010 (2017)}.
\bibitem{Cheng2016} R. Cheng, S. Okamoto, and D. Xiao, Spin Nernst effect of magnons in collinear antiferromagnets, \hcite{10.1103/physrevlett.117.217202}{Phys. Rev. Lett. \textbf{117}(21), 217202 (2016)}.
\bibitem{Zyuzin2016} V. A. Zyuzin and A. A. Kovalev, Magnon spin Nernst effect in antiferromagnets, \hcite{10.1103/physrevlett.117.217203}{Phys. Rev. Lett. \textbf{117}(21), 217203 (2016)}.
\bibitem{Kondo2019} H. Kondo, Y. Akagi, and H. Katsura, $\mathbb Z_2$ topological invariant for magnon spin Hall systems, \hcite{10.1103/physrevb.99.041110}{Phys. Rev. B \textbf{99}(4), 041110(R) (2019)}.
\bibitem{ZhangSNE2022} H. Zhang and R. Cheng, A perspective on magnon spin Nernst effect in antiferromagnets, \hcite{10.1063/5.0084359}{Appl. Phys. Lett. \textbf{120}(9), 090502 (2022)}.
\bibitem{ZhangAltFOP2026} M.-H. Zhang, X. Guo, and D.-X. Yao, Dirac points and Weyl phase in a honeycomb altermagnet, \hcite{10.15302/frontphys.2026.095208}{Front. Phys. \textbf{21}(9), 095208 (2026)}.
\bibitem{Wang2011} F. Wang and Y. Ran, Nearly flat band with Chern number $C=2$ on the dice lattice, \hcite{10.1103/physrevb.84.241103}{Phys. Rev. B \textbf{84}(24), 241103(R) (2011)}.
\bibitem{Flach2014} S. Flach, D. Leykam, J. D. Bodyfelt, P. Matthies, and A. S. Desyatnikov, Detangling flat bands into Fano lattices, \hcite{10.1209/0295-5075/105/30001}{EPL \textbf{105}(3), 30001 (2014)}.
\bibitem{Morfonios2021} C. V. Morfonios, M. R\"{o}ntgen, M. Pyzh, and P. Schmelcher, Flat bands by latent symmetry, \hcite{10.1103/physrevb.104.035105}{Phys. Rev. B \textbf{104}(3), 035105 (2021)}.
\bibitem{Malki2019} M. Malki and G. S. Uhrig, Delocalization of edge states in topological phases, \hcite{10.1209/0295-5075/127/27001}{EPL \textbf{127}(2), 27001 (2019)}.
\bibitem{Hasan2010} M. Z. Hasan and C. L. Kane, Colloquium: Topological insulators, \hcite{10.1103/revmodphys.82.3045}{Rev. Mod. Phys. \textbf{82}(4), 3045 (2010)}.
\bibitem{Qi2011} X.-L. Qi and S.-C. Zhang, Topological insulators and superconductors, \hcite{10.1103/revmodphys.83.1057}{Rev. Mod. Phys. \textbf{83}(4), 1057 (2011)}.
\bibitem{Mook2014} A. Mook, J. Henk, and I. Mertig, Edge states in topological magnon insulators, \hcite{10.1103/physrevb.90.024412}{Phys. Rev. B \textbf{90}(2), 024412 (2014)}.
\bibitem{Zhitomirsky2013} M. E. Zhitomirsky and A. L. Chernyshev, Colloquium: Spontaneous magnon decays, \hcite{10.1103/revmodphys.85.219}{Rev. Mod. Phys. \textbf{85}(1), 219 (2013)}.
\end{thebibliography}
\end{document}